\documentclass[notitlepage,a4paper,aps,prd,onecolumn,superscriptaddress,nofootinbib,groupedaddress,longbibliography]{revtex4-2}
\usepackage[utf8]{inputenc}
\usepackage[T1]{fontenc}
\usepackage[svgnames]{xcolor}
\usepackage{amsfonts}
\usepackage{amssymb}
\usepackage{amsmath}
\usepackage{amsthm}
\usepackage{tikz}
\usepackage{array}
\usepackage[hang,raggedright]{subfigure}
\usepackage[colorlinks,hyperindex,plainpages=false]{hyperref}

\newtheorem{thm}{Theorem}

\usetikzlibrary{external,decorations.markings}

\DeclareMathOperator{\sgn}{sgn}
\newcommand{\dd}{\mathrm{d}}
\newcommand{\func}[5]{\begin{array}{r*4{>{\displaystyle}c}}{#1} &: &{#2} &\to &{#3}\\&& {#4} &\mapsto &{#5}\end{array}}

\begin{document}

\title{Flux through a Möbius strip revisited: electrodynamics in non-orientable space(time)}

\author{Manuel Hohmann}
\email{manuel.hohmann@uol.de}
\affiliation{Laboratory of Theoretical Physics, Institute of Physics, University of Tartu, W. Ostwaldi 1, 50411 Tartu, Estonia}

\begin{abstract}
We discuss the question whether there exists a well-defined notion of flux through a Möbius strip. We illustrate this question with different examples, and find that the answer depends on the embedding into its ambient space, as well as the choice of magnetic flux or electric current and displacement. If the ambient space itself is non-orientable, only the latter is well-defined for a Möbius strip, while only the former is well-defined for a cylinder.
\end{abstract}

\maketitle


\section{Motivation}\label{sec:motivation}
One of the most simple examples of a non-orientable manifold is the Möbius strip~\cite{Pickover:2006ms}. Its standard embedding in Euclidean space \(\mathbb{R}^3\) renders it as a closed strip with only one edge and one side. While the former is a genuine, intrinsic property of the Möbius strip, the latter is not, and in fact depends on the embedding and the choice of the ambient space. In particular, embedding the Möbius strip in a non-orientable manifold \(Q\), it is possible that it actually has two distinguishable sides. At the same time, manifolds which intuitively have two sides in their standard embedding, such as cylinder, may have only one side when they are embedded in a non-orientable space.

The question of orientation and orientability plays a crucial role, e.g., in electrodynamics. This is due to the fact that charges, currents and fluxes are calculated as integrals over charge densities, current densities and flux densities, and such integrals require an orientation to be chosen. This is of particular importance in the famous Stokes' theorem~\cite{Frankel:2011gop}. In the narrower sense, it is the geometric foundation of Faraday's law, which relates the flux through a (compact) surface to the current along its boundary. In the more general, geometric sense, it relates the integral of the exterior derivative of a differential form over a compact manifold to the integral of the differential form itself over its boundary. In this formulation it also includes Gauss' law, which relates the flux through a closed surface to its enclosed charge.

Naturally the question arises whether quantities such as the ``flux through a Möbius strip'' can be defined, or are rendered meaningless by its lack of orientability. A naive treatment can lead to the conclusion that such a quantity leads to ambiguities and even raise doubts on the validity of Stokes's theorem for non-orientable manifolds such as the Möbius strip~\cite{Fernandez-Jambrina:2021fms}. However, it turns out that the correct answer to this question is far more subtle and complex. The fallacy of this naive treatment lies in the identification of flux densities as vector fields, and to study the ``flux of a vector field''. A rigorous geometric treatment considers quantities which can be integrated as differential forms instead, and one must further distinguish between twisted and untwisted differential forms~\cite{Burke:1985adg}, which transform differently under reflections. This distinction is of particular importance in electrodynamics, in which the electric displacement is described by a twisted two-form, while the magnetic flux density is described by an untwisted two-form~\cite{Hehl:2001ced}.

Although this distinction may appear superficial for a treatment of electrodynamics in Euclidean space (and Minkowski spacetime), it becomes crucial if one considers non-orientable spaces and spacetimes~\cite{Gelman:1970hpv,Brevik:1972pav}. One finds that non-orientable geometries may carry net charge~\cite{Sorkin:1977wq,Diemer:1999hy,Alvarez:2004iy,Pauschenwein:2004ems,Stewart:2007}, and that the question of twisted vs. untwisted differential forms of charge densities is even crucial to the question whether charges can exist in a non-orientable space(time)~\cite{Itin:2009ecs,Giulini:2009ts}. While this is obviously relevant for non-orientable manifolds embedded in a locally Euclidean space (and locally Minkowskian spacetime), which can easily be realized in laboratory experiments, it is less obvious whether spacetime as an ambient manifold could be non-orientable. A prototypical example of a non-orientable spacetime is given by an intra-spacetime wormhole, which entails a reflection upon passing through, much like a Möbius strip is obtained by gluing two ends of a paper strip with a twist~\cite{Dokuchaev:2013ssa}, and such a non-orientability may even be experimentally determined~\cite{Hadley:2002fr,Hadley:2017rkd,Lemos:2021jzy,Lemos:2021rya,Lemos:2022rms,Bielinska:2022rch}.

The aim of this article is to provide a few illustrative examples for the integral form of two Maxwell equations: Faraday's law and the Ampere-Maxwell law. For this purpose, we consider two different ambient spatial manifolds, one of them being orientable and the other non-orientable, and embed in each of them a cylinder and a Möbius strip. While their embedding into an orientable ambient space leads to the well-known conclusion that a well-defined notion of flux exists only for a cylinder, being an orientable surface, but not for the non-orientable Möbius strip, one finds a less intuitive result for the non-orientable embedding space. It turns out that in this case, either the electric current and displacement or the magnetic flux are defined for the given embedded surfaces, but not both.

The outline of this article is as follows. In section~\ref{sec:pre}, we briefly review the required mathematical and physical notions and state our conventions. In section~\ref{sec:mscyl}, we apply these notions to several illustrative examples, given by the embeddings of a cylinder and a Möbius strip in orientable and non-orientable ambient spaces. We end with a conclusion in section~\ref{sec:conclusion}.

\section{Mathematical and physical preliminaries}\label{sec:pre}
We start with a brief review and illustration of the required mathematical notions. First, we discuss twisted and untwisted differential forms in section~\ref{ssec:forms}, as well as their geometric interpretation and visualization. We then come to inner and outer orientations in section~\ref{ssec:orient}, for which we also provide a visualization. Next, we cover integration of differential forms in section~\ref{ssec:stokes}, together with Stokes's theorem. We finally summarize Maxwell's equations in their infinitesimal and integral forms in section~\ref{ssec:maxwell} and discuss how these formulations are related to each other.

\subsection{(Twisted) differential forms}\label{ssec:forms}
We first give a brief introduction to (twisted) differential forms on the manifolds introduced in the previous sections, in order to clarify the notations and conventions we use. We denote by \(\Omega^k(Q)\) with \(k \in \mathbb{N}\) the space of differential $k$-forms, i.e., sections of the exterior bundle \(\Lambda^kT^*Q\). Similarly, we denote by \(\bar{\Omega}^k(Q)\) with \(k \in \mathbb{N}\) the space of twisted $k$-forms, i.e., sections of the bundle \(\Lambda^kT^*Q \otimes DM\), where by \(DM\) we denote the orientation line bundle. The latter can most conveniently be defined as the vector bundle \(DQ = FM \times_{\delta} \mathbb{R}\) associated to the general linear frame bundle \(FQ\) by the representation
\begin{equation}\label{eq:orrep}
\func{\delta}{\mathrm{GL}(n, \mathbb{R})}{\mathbb{R}}{g}{\sgn\det g}\,,
\end{equation}
where \(n = \dim Q\). We can write (twisted) $k$-forms in coordinates \((x^a)\) as
\begin{equation}\label{eq:formcoord}
\mathbf{U} = \frac{1}{k!}U_{a_1 \cdots a_k}\dd x^{a_1} \wedge \ldots \wedge \dd x^{a_k} \in \Omega^k(Q)\,, \quad
\boldsymbol{\mathfrak{T}} = \frac{1}{k!}\mathfrak{T}_{a_1 \cdots a_k}\dd x^{a_1} \wedge \ldots \wedge \dd x^{a_k} \otimes \eth \in \bar{\Omega}^k(Q)\,,
\end{equation}
denoting by \(\dd x^a\) and \(\eth\) the coordinate bases of \(T^*M\) and \(DM\), respectively, where we use gothic script for twisted forms. Under a change of coordinates to \((x'^a)\) these transform as
\begin{equation}
\dd x'^a = \frac{\partial x'^a}{\partial x^b}\dd x^b\,, \quad
\eth' = \sgn\det\frac{\partial x'}{\partial x}\eth\,,
\end{equation}
from which follows that the components transform as
\begin{equation}
U'_{a_1 \cdots a_k} = U_{b_1 \cdots b_k}\frac{\partial x^{b_1}}{\partial x'^{a_1}} \cdots \frac{\partial x^{b_k}}{\partial x'^{a_k}}\,, \quad
\mathfrak{T}'_{a_1 \cdots a_k} = \mathfrak{T}_{b_1 \cdots b_k}\frac{\partial x^{b_1}}{\partial x'^{a_1}} \cdots \frac{\partial x^{b_k}}{\partial x'^{a_k}}\sgn\det\frac{\partial x}{\partial x'}\,.
\end{equation}
The geometric interpretation of a $k$-form is that of a density of infinitesimal submanifolds of codimension \(k\). We illustrate this by giving a few explicit examples in a three-dimensional space, \(\dim Q = 3\), which we visualize with symbolic drawings, follows~\cite{Burke:1985adg}:
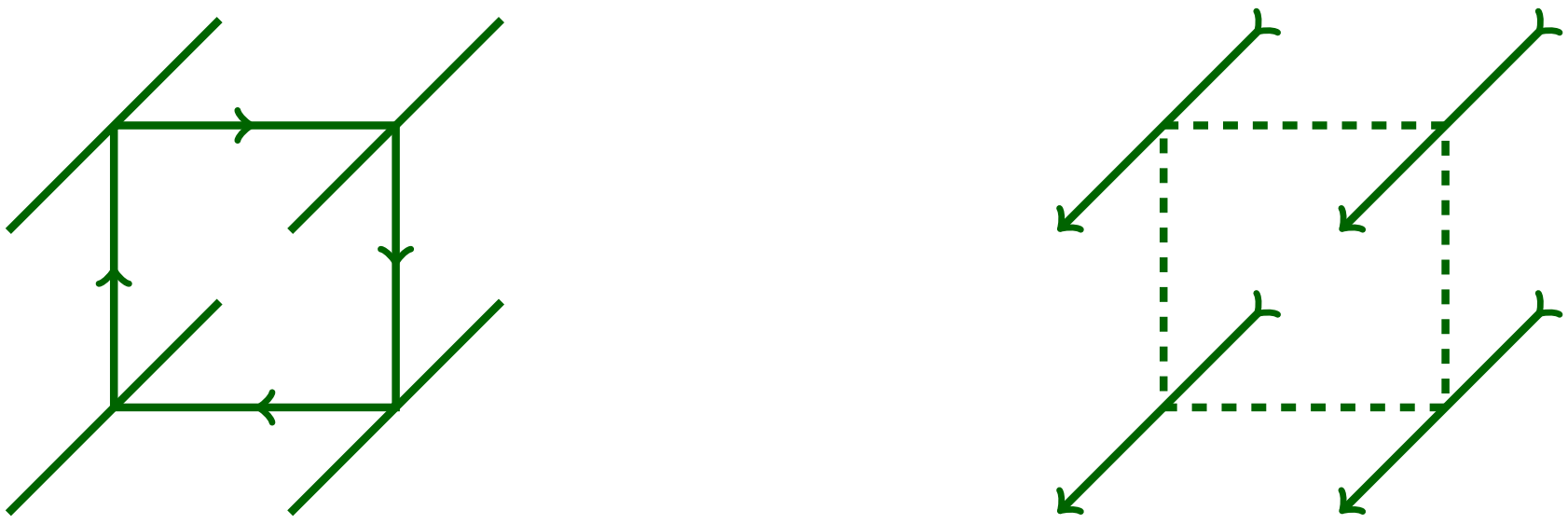
\begin{figure}
\begin{center}
\subfigure[In the untwisted case, hyperplanes are ordered, indicated by a connecting arrow.]{
\label{fig:oneformu}
\tikzsetnextfilename{oneformu}
\begin{tikzpicture}
\draw[white] (-7,0) -- (0,0);
\draw[DarkGreen,ultra thick] (-5,-2) -- (-5,1) -- (-4,2) -- (-4,-1) -- (-5,-2);
\draw[DarkGreen,ultra thick] (-3,-2) -- (-3,1) -- (-2,2) -- (-2,-1) -- (-3,-2);
\draw[DarkGreen,ultra thick,>->] (-4.5,0) -- (-2.5,0);
\end{tikzpicture}
}
\subfigure[In the twisted case, hyperplanes carry an inner orientation.]{
\label{fig:oneformt}
\tikzsetnextfilename{oneformt}
\begin{tikzpicture}[decoration={markings,mark=between positions 0.175 and 0.925 step 0.25 with {\arrow{>}}}]
\draw[white] (0,0) -- (7,0);
\draw[DarkGreen,ultra thick,postaction={decorate}] (2,-2) -- (2,1) -- (3,2) -- (3,-1) -- (2,-2);
\draw[DarkGreen,ultra thick,postaction={decorate}] (4,-2) -- (4,1) -- (5,2) -- (5,-1) -- (4,-2);
\draw[DarkGreen,ultra thick,dashed] (2.5,0) -- (4.5,0);
\end{tikzpicture}
}
\end{center}
\caption{Visualization of one-forms on a three-dimensional manifold. A one-form can be visualized as a density of hyperplanes (codimension 1 submanifolds). At each point, we have a covector, which is represented by two parallel infinitesimal hyperplane segments. The magnitude can be represented by their inverse distance: larger magnitude corresponds to smaller distance.}
\label{fig:oneform}
\end{figure}
\begin{figure}
\begin{center}
\subfigure[In the untwisted case, line segments are ordered, indicated by connecting arrows, in either clockwise or counterclockwise direction.]{
\label{fig:twoformu}
\tikzsetnextfilename{twoformu}
\begin{tikzpicture}[decoration={markings,mark=between positions 0.125 and 0.875 step 0.25 with {\arrow{>}}}]
\draw[white] (-7,0) -- (0,0);
\draw[DarkGreen,ultra thick] (-2,2) -- +(-1.5,-1.5);
\draw[DarkGreen,ultra thick] (-2,0) -- +(-1.5,-1.5);
\draw[DarkGreen,ultra thick] (-4,2) -- +(-1.5,-1.5);
\draw[DarkGreen,ultra thick] (-4,0) -- +(-1.5,-1.5);
\draw[DarkGreen,ultra thick,postaction={decorate}] (-4.75,1.25) -- ++(2,0) -- ++(0,-2) -- ++(-2,0) -- ++(0,2);
\end{tikzpicture}
}
\subfigure[In the twisted case, line segments carry an inner orientation, i.e., a direction.]{
\label{fig:twoformt}
\tikzsetnextfilename{twoformt}
\begin{tikzpicture}
\draw[white] (0,0) -- (7,0);
\draw[DarkGreen,ultra thick,>->] (3,2) -- +(-1.5,-1.5);
\draw[DarkGreen,ultra thick,>->] (3,0) -- +(-1.5,-1.5);
\draw[DarkGreen,ultra thick,>->] (5,2) -- +(-1.5,-1.5);
\draw[DarkGreen,ultra thick,>->] (5,0) -- +(-1.5,-1.5);
\draw[DarkGreen,ultra thick,dashed] (2.25,1.25) -- ++(2,0) -- ++(0,-2) -- ++(-2,0) -- ++(0,2);
\end{tikzpicture}
}
\end{center}
\caption{Visualization of two-forms on a three-dimensional manifold. A two-form can be visualized as a density of codimension 2 submanifolds. At each point, this can be represented by a polygon of infinitesimal line segments in the given three-dimensional case. Similarly to the one-form case, the magnitude is represented by the inverse enclosed area: larger magnitude corresponds to smaller area.}
\label{fig:twoform}
\end{figure}
\begin{enumerate}
\item
An untwisted one-form \(\mathbf{U} \in \Omega^1(Q)\) can be interpreted as a density of infinitesimal submanifolds of codimension 1, or hyperplanes, and hence planes in a three-dimensional ambient space \(Q\). At each point \(q \in Q\), the covector \(\mathbf{U}(q)\) can be represented by a pair of parallel infinitesimal plane segments, indicating the directions (tangent vectors) which are annihilated by \(\mathbf{U}(q)\). In the untwisted case, these are ordered, and the order indicates the sign of the scalar product between a vector and a covector. The magnitude of this is indicated by their inverse distance. This is visualized in figure~\ref{fig:oneformu}.
\item
A twisted one-form \(\boldsymbol{\mathfrak{T}} \in \Omega^1(Q)\) can likewise be interpreted as a density of infinitesimal hyperplanes, represented by a pair of infinitesimal hyperplane segments at each point \(q \in Q\) visualizing the twisted covector \(\boldsymbol{\mathfrak{T}}(q)\). Unlike the untwisted case, however, these are not ordered. Instead, they are prescribed an ``inner orientation'', indicating a direction of rotation around their connecting axis. We show this in figure~\ref{fig:oneformt}.
\item
An untwisted two-form \(\mathbf{U} \in \Omega^2(Q)\) can be interpreted as a density of infinitesimal submanifolds of codimension 2. In a three-dimensional ambient space \(Q\) these are infinitesimal line segments, whose direction agrees with the normal direction. As in the untwisted one-form case, these are ordered, and their inverse enclosed area indicates the magnitude. This is shown in figure~\ref{fig:twoformu}.
\item
Finally, also twisted two-forms \(\boldsymbol{\mathfrak{T}} \in \Omega^2(Q)\) describe densities of infinitesimal submanifolds of codimension 2, and thus line segments in a three-dimensional space. In contrast to the untwisted case, they are not ordered, but directed. A visualization is shown in figure~\ref{fig:twoformt}.
\end{enumerate}
Alternatively, two-forms in a three-dimensional space may also be visualized as ``flux tubes'' with a prescribed inner or outer orientation, whose inverse cross section area indicates the magnitude~\cite{Hehl:2001ced}.

\subsection{Inner and outer orientation}\label{ssec:orient}
We now come to the two relevant notions of orientation we will be using: inner and outer orientation. For this purpose, we will consider a manifold \(I\), embedded in an ambient manifold \(Q\), and denote the embedding by \(\iota: I \to Q\). This allows us to define the following:
\begin{enumerate}
\item
An \emph{inner orientation} on \(I\) is a (global) section of its orientation bundle
\begin{equation}
OI = FI \times_{\delta} \{-1, 1\}\,,
\end{equation}
similarly to the orientation line bundle defined in the previous section, but restricting the fiber to only two points. Note that \(OI\) possesses global sections if and only if \(I\) is (inner) orientable. The latter means that the total space of its frame bundle \(FI\) decomposes into two connected components per connected component of \(I\). An inner orientation is precisely the choice of one of these connected components of \(FI\) for each connected component of \(I\), whose elements are regarded as ``positively oriented frames''. Further, note that an inner orientation defines an intrinsic property of \(I\), which exists independently of its embedding or the ambient manifold \(Q\).
\item
In contrast to the former, an \emph{outer orientation} on \(I\), embedded in the ambient manifold \(Q\), is defined only with respect to the embedding \(\iota\). Instead of the frame bundle \(FI\) of the tangent bundle \(TI\), whose elements are tangent frames of \(I\), it utilizes the frame bundle of the \emph{transverse bundle} \(TQ/TI\), whose fibers are the quotient spaces \(T_pQ/T_pI\) for \(p \in I\), and whose elements are equivalence classes of tangent vectors of \(Q\). Denoting this transverse frame bundle by \(\bar{F}\iota\), an outer orientation becomes a section of the associated bundle \(\bar{O}\iota = \bar{F}\iota \times_{\delta} \{-1, 1\}\). As for inner orientations, global sections of this bundle exist only if \(\bar{F}\iota\) decomposes into two connected components for each connected component of \(I\), and an orientation chooses one of these connected components, whose elements are regarded as positively oriented transverse frames.
\end{enumerate}
We also need to use the fact that an (either inner or outer) orientation on \(I\) also induces the corresponding type of orientation on its boundary \(\partial I\). This is most easily seen by understanding an orientation as a choice of positively ordered frames of either the tangent bundle or its transverse bundle:
\begin{figure}
\begin{center}
\subfigure[Inner orientation: if \((\xi, e_1)\) is a positively ordered frame on \(I\), then \((e_1)\) is positively ordered on \(\partial I\).]{
\label{fig:orienti}
\tikzsetnextfilename{orienti}
\begin{tikzpicture}
\draw[white] (-7,0) -- (0,0);
\fill[black!20!white] (-1,0) rectangle (-6,-3);
\draw[thick] (-1,0) -- (-6,0);
\draw[ultra thick,red,->] (-3,-1.5) arc (-180:180:0.75);
\draw[ultra thick,blue,->] (-4,-1.5) arc (360:0:0.75);
\draw[ultra thick,red,->] (-1.5,0) -- (-3,0) node [above] {$e_1$};
\draw[ultra thick,blue,->] (-5.5,0) -- (-4,0) node [above] {$e_1$};
\draw[ultra thick,red,->] (-1.5,0) -- (-1.5,1.5) node [left] {$\xi$};
\draw[ultra thick,blue,->] (-5.5,0) -- (-5.5,1.5) node [right] {$\xi$};
\end{tikzpicture}
}
\subfigure[Inner orientation: if \((f_1)\) is a positively ordered transverse frame on \(I\), then \((f_1, \xi)\) is positively ordered on \(\partial I\).]{
\label{fig:oriento}
\tikzsetnextfilename{oriento}
\begin{tikzpicture}[decoration={markings,mark=at position 0.5 with {\arrow{>}}}]
\draw[white] (0,0) -- (7,0);
\fill[black!20!white] (1,0) rectangle (6,-3);
\draw[thick] (1,0) -- (6,0);
\draw[red] (4.25,-1.25) node {$\boldsymbol{\otimes}$};
\draw[red] (4.25,-2.25) node {$\boldsymbol{\otimes}$};
\draw[red] (5.25,-1.25) node {$\boldsymbol{\otimes}$};
\draw[red] (5.25,-2.25) node {$\boldsymbol{\otimes}$};
\draw[blue] (1.75,-1.25) node {$\boldsymbol{\odot}$};
\draw[blue] (1.75,-2.25) node {$\boldsymbol{\odot}$};
\draw[blue] (2.75,-1.25) node {$\boldsymbol{\odot}$};
\draw[blue] (2.75,-2.25) node {$\boldsymbol{\odot}$};
\draw[ultra thick,red,postaction={decorate},dashed] (4.75,-0.75) arc [start angle=-90, end angle=90, x radius=0.375, y radius=0.75];
\draw[ultra thick,red,postaction={decorate}] (4.75,0.75) arc [start angle=90, end angle=270, x radius=0.375, y radius=0.75];
\draw[ultra thick,blue,postaction={decorate}] (2.25,-0.75) arc [start angle=270, end angle=90, x radius=0.375, y radius=0.75];
\draw[ultra thick,blue,postaction={decorate},dashed] (2.25,0.75) arc [start angle=90, end angle=-90, x radius=0.375, y radius=0.75];
\draw[thick,red,dashed,->] (4.75,0) -- (5.5,0.75) node [above right] {$f_1$};
\draw[thick,red,->] (4.75,0) -- (4.75,1.5) node [right] {$\xi$};
\draw[thick,blue,->] (2.25,0) -- (1.5,-0.75) node [below left] {$f_1$};
\draw[thick,blue,->] (2.25,0) -- (2.25,1.5) node [right] {$\xi$};
\end{tikzpicture}
}
\end{center}
\caption{Orientations of a two-dimensional manifold and corresponding induced orientations on its (one-dimensional) boundary, embedded in a three-dimensional ambient space. The two possible orientations are shown in blue and red, respectively. \(\xi \in T_pI\) is an outward pointing vector tangent to \(I\) and transverse to \(\partial I\) at \(p \in \partial I\).}
\label{fig:orient}
\end{figure}
\begin{enumerate}
\item
We first take a look at the inner orientation case. Let \(p \in \partial I\) be a point at the boundary and \((e_1, \ldots, e_m) \in F_p\partial I\) with \(m = \dim\partial I\) a tangent frame of \(\partial I\), and let \(I\) be equipped with an inner orientation. We define \((e_1, \ldots, e_m)\) to be positively oriented if and only if \((\xi, e_1, \ldots, e_m) \in F_pI\) is a positively oriented frame, where \(\xi \in T_pI\) is an outward pointing vector tangent to \(I\) and transverse to \(\partial I\). This is illustrated in figure~\ref{fig:orienti}.
\item
For the outer orientation case, the construction proceeds in the opposite direction. Consider a positively ordered transverse frame \((f_1, \ldots, f_n) \in \bar{F}_p\iota\) at \(p \in \partial I\), as well as an outward pointing vector \(\xi \in T_pI\) tangent to \(I\) and transverse to \(\partial I\). Then \((f_1, \ldots, f_n, \xi) \in \bar{F}_p\partial\iota\) is regarded as positively oriented, where \(\partial\iota: \partial I \to Q\) denotes the induced embedding of \(\partial I\) in \(Q\). We illustrate this in figure~\ref{fig:oriento}.
\end{enumerate}
Note that this induced orientation is defined only in the direction \(I \Rightarrow \partial I\), but not vice versa. In fact, it is possible that \(\partial I\) is orientable, while \(I\) is not. The Möbius strip \(M\) is a prominent example, since it is non-orientable, but its boundary \(\partial M \cong S^1\) is orientable.

\subsection{Integrals and Stokes' theorem}\label{ssec:stokes}
The last mathematical notion we review is the integration of (twisted) differential forms on a manifold. For brevity, we restrict ourselves to integrals over parametrized subsets; see e.g.~\cite{Frankel:2011gop} for a more complete discussion. Let \(\iota: I \cong (0,1)^n \to Q\) an embedding, and \((y^{\mu}, \mu = 1, \ldots, k)\) the canonical coordinates on \(I\), and choose coordinates \((x^a, a = 1, \ldots, n)\) on \(Q\) such that \(x^1 = y^1, \ldots, x^k = y^k\). Further, we will choose the inner orientation on \(I\) such that
\begin{equation}
\left(\frac{\partial}{\partial x^1}, \ldots, \frac{\partial}{\partial x^k}\right) \in \Gamma(FI)
\end{equation}
is a positively ordered frame. Analogously, we choose the outer orientation such that
\begin{equation}
\left(\frac{\partial}{\partial x^{k+1}}, \ldots, \frac{\partial}{\partial x^n}\right) \in \Gamma(\bar{F}\iota)
\end{equation}
is also positively ordered. Then the integral of the differential forms~\eqref{eq:formcoord} is defined as
\begin{equation}
\int_I\mathbf{U} = \int_0^1\dd x^1 \cdots \int_0^1\dd x^k\,U_{1 \cdots k}\,, \quad
\int_I\boldsymbol{\mathfrak{T}} = \int_0^1\dd x^1 \cdots \int_0^1\dd x^k\,\mathfrak{T}_{1 \cdots k}\,.
\end{equation}
An important property of the integration of differential forms is Stokes' theorem, which can be formulated as follows.
\begin{thm}[Stokes]
Let \(I\) be an inner-oriented embedded $k$-dimensional submanifold of an ambient space \(Q\) and \(\mathbf{U} \in \Omega^{k-1}(Q)\) an untwisted $k$-form. Then
\begin{equation}
\int_I\dd\mathbf{U} = \int_{\partial I}\mathbf{U}\,.
\end{equation}
Analogously, let \(I\) be an outer-oriented embedded $k$-dimensional submanifold of an ambient space \(Q\) and \(\boldsymbol{\mathfrak{T}} \in \bar{\Omega}^{k-1}(Q)\) a twisted $k$-form. Then
\begin{equation}
\int_I\dd\boldsymbol{\mathfrak{T}} = \int_{\partial I}\boldsymbol{\mathfrak{T}}\,.
\end{equation}
\end{thm}
Note that this holds in general, both for twisted and untwisted differential forms, and not only the coordinate example given above; see~\cite{Frankel:2011gop} for a proof of both cases. It is important to note the conditions given in the theorem: for the untwisted case, \(I\) must possess an inner orientation, while for the untwisted case, \(I\) must possess an outer orientation. Otherwise, the left hand side of the corresponding equation would simply not be defined. Also note that the right hand side may be defined, i.e., \(\partial I\) carries an orientation, while the left hand side is not, i.e., \(I\) is non-orientable, as discussed at the end of the previous section; since the condition is on \(I\), it follows that the equation is not well-defined.

\subsection{Electrodynamics and Maxwell's equations}\label{ssec:maxwell}
We finally state the conventions we use for our chosen formulation of electrodynamics in terms of differential forms. In our convention, the infinitesimal version of Maxwell's equations reads~\cite{Hehl:2001ced}
\begin{equation}
\dd\mathbf{E} = -\dot{\mathbf{B}}\,, \quad
\dd\mathbf{B} = 0\,, \quad
\dd\boldsymbol{\mathfrak{H}} = \boldsymbol{\mathfrak{j}} + \dot{\boldsymbol{\mathfrak{D}}}\,, \quad
\dd\boldsymbol{\mathfrak{D}} = \boldsymbol{\rho}\,,
\end{equation}
where
\begin{equation}
\mathbf{E} \in \Omega^1(Q)\,, \quad
\mathbf{B} \in \Omega^2(Q)\,, \quad
\boldsymbol{\mathfrak{H}} \in \bar{\Omega}^1(Q)\,, \quad
\boldsymbol{\mathfrak{D}} \in \bar{\Omega}^2(Q)\,, \quad
\boldsymbol{\mathfrak{j}} \in \bar{\Omega}^2(Q)\,, \quad
\boldsymbol{\rho} \in \bar{\Omega}^3(Q)
\end{equation}
are the electric and magnetic field strength, magnetic and electric excitation, as well as the electric current and charge densities, respectively. In Maxwell-Lorentz electrodynamics, the twisted excitation forms are related to their untwisted field strength counterparts by the relation \(\boldsymbol{\mathfrak{H}} \sim \star\mathbf{B}\) and \(\boldsymbol{\mathfrak{D}} \sim \star\mathbf{E}\), through the Hodge operator \(\star\) defined by the spatial metric. We also note the potential equations
\begin{equation}
\dd\mathbf{A} = \mathbf{B}\,, \quad
\dd\boldsymbol{\varphi} = -\mathbf{E} - \dot{\mathbf{A}}\,,
\end{equation}
where
\begin{equation}
\boldsymbol{\varphi} \in \Omega^0(Q)\,, \quad
\mathbf{A} \in \Omega^1(Q)\,.
\end{equation}
From this infinitesimal form of the equations, one can obtain their integrating form by integrating them over suitable domains and employing Stokes' theorem. Doing so yields the integrated equations
\begin{subequations}
\begin{align}
\int_{\partial I^2}\mathbf{E} &= \int_{I^2}\dd\mathbf{E} = -\int_{I^2}\dot{\mathbf{B}}\,, &
\int_{\partial O^2}\boldsymbol{\mathfrak{H}} &= \int_{O^2}\dd\boldsymbol{\mathfrak{H}} = \int_{O^2}\left(\boldsymbol{\mathfrak{j}} + \dot{\boldsymbol{\mathfrak{D}}}\right)\,,\label{eq:maxwell2}\\
\int_{\partial I^3}\mathbf{B} &= \int_{I^3}\dd\mathbf{B} = 0\,, &
\int_{\partial O^3}\boldsymbol{\mathfrak{D}} &= \int_{O^3}\dd\boldsymbol{\mathfrak{D}} = \int_{O^3}\boldsymbol{\rho}\,,\label{eq:maxwell3}
\end{align}
\end{subequations}
These are the integral forms of Faraday's law, the Ampere-Maxwell law, the absence of magnetic charges and Gauss's law, respectively. Note that for these equations to hold, the integral on the left hand side must be well-defined; the right hand side is then also well-defined. This is the case if and only if \(I^2, I^3\) are inner-orientable and \(O^2, O^3\) are outer-orientable, where the superscript indicates their dimension.

\section{One- and two-sided Möbius strip and cylinder}\label{sec:mscyl}
As an illustrative example, we now explicitly calculate the integrals of twisted and untwisted forms, whenever they are defined, on a few manifolds, which are inner and / or outer orientable. These are given by one- and two sided cylinders and Möbius strips, embedded in orientable and non-orientable embedding spaces. We first define the manifolds and their orientations along with suitable atlases in section~\ref{ssec:coord}. In section~\ref{ssec:integ} we then calculate the integrals. Unsurprisingly, we see that Stokes' theorem holds for all presented cases. We apply our findings to the notions of magnetic flux as well as electric current and displacement in section~\ref{ssec:flux}.

\subsection{Manifolds and coordinates}\label{ssec:coord}
We start by defining the ambient manifolds we will be discussing in this article, which we collectively denote by \(Q\) and define by providing two coordinate charts and their transition functions. These coordinate charts are defined on the codomains
\begin{equation}
(u, v, \phi) \in \mathbb{R}^2 \times (-\pi, \pi)\,, \quad
(\tilde{u}, \tilde{v}, \tilde{\phi}) \in \mathbb{R}^2 \times (0, 2\pi)\,.
\end{equation}
We now define two different manifolds. Both manifolds share one common transition function
\begin{equation}
u = \tilde{u}\,, \quad
v = \tilde{v}\,, \quad
\phi = \tilde{\phi}\,,
\end{equation}
defined on the intersection \(0 < \phi = \tilde{\phi} < \pi\). For the second transition function, defined for \(-\pi < \phi < 0\) and \(\pi < \tilde{\phi} < 2\pi\), we have two choices:
\begin{enumerate}
\item
Choosing
\begin{equation}
u = \tilde{u}\,, \quad
v = -\tilde{v}\,, \quad
\phi = \tilde{\phi} - 2\pi\,,
\end{equation}
we see that the first coordinate constitutes a trivial factor \(\mathbb{R}\), while the remaining two coordinates parametrize the infinite Möbius strip \(M\), so that the total manifold is \(Q \cong \mathbb{R} \times M\).
\item
Alternatively, we may consider
\begin{equation}
u = -\tilde{u}\,, \quad
v = -\tilde{v}\,, \quad
\phi = \tilde{\phi} - 2\pi\,.
\end{equation}
Also in this case we find that the last two coordinates parametrize the infinite Möbius strip, but the same holds true for the first and the last coordinate. Interpreting the infinite Möbius strip as a real line bundle over the circle \(S^1\), we see that this space is the trivial bundle \(Q \cong M \oplus M \cong \mathbb{R}^2 \times S^1\).
\end{enumerate}
Note that we could equally well have defined these manifolds with different sets of coordinate charts, which we also introduce here, as they will turn out to be more convenient for some of the examples we will discuss below. These are given by the following transition functions:
\begin{enumerate}
\setcounter{enumi}{2}
\item
Choosing
\begin{equation}
u = -\tilde{u}\,, \quad
v = \tilde{v}\,, \quad
\phi = \tilde{\phi} - 2\pi\,,
\end{equation}
we once again obtain the manifold \(Q \cong \mathbb{R} \times M\).
\item
If we consider
\begin{equation}
u = \tilde{u}\,, \quad
v = \tilde{v}\,, \quad
\phi = \tilde{\phi} - 2\pi\,,
\end{equation}
we find the manifold \(Q \cong \mathbb{R}^2 \times S^1\), which is obvious in these coordinates.
\end{enumerate}
For convenience, we introduce two constants \(\epsilon_u, \epsilon_v \in \{+1, -1\}\), which determine the choice of the second transition as
\begin{equation}
u = \epsilon_u\tilde{u}\,, \quad
v = \epsilon_v\tilde{v}\,, \quad
\phi = \tilde{\phi} - 2\pi\,,
\end{equation}
Clearly, we have \(Q \cong \mathbb{R} \times M\) for \(\epsilon_u\epsilon_v = -1\) and \(Q \cong \mathbb{R}^2 \times S^1\) for \(\epsilon_u\epsilon_v = 1\). It follows that we have
\begin{equation}
\frac{\partial x'^a}{\partial x^b} = \begin{cases}
\mathrm{diag}(1, 1, 1) & \text{if } 0 < \phi < \pi\,,\\
\mathrm{diag}(\epsilon_u, \epsilon_v, 1) & \text{if } -\pi < \phi < 0\,.
\end{cases}
\end{equation}
For both manifolds, we then further define two submanifolds, which we commonly denote by \(I \subset Q\), by the condition
\begin{equation}
u = \tilde{u} = 0\,, \quad
|v| = |\tilde{v}| < a\,,
\end{equation}
where \(a > 0\). These obviously have the boundary \(\partial I\) given by
\begin{equation}
u = \tilde{u} = 0\,, \quad
|v| = |\tilde{v}| = a\,.
\end{equation}
By the virtue of providing four different atlases, two for each ambient manifold, this single definition yields two different submanifolds for each ambient manifold. Explicitly, we have the following cases:
\begin{enumerate}
\item
In the case \(u = \tilde{u}, v = -\tilde{v}\), the latter equation implies that \(I\) is diffeomorphic to a Möbius strip of width \(2a\). In contrast to its conventional embedding in \(\mathbb{R}^3\), however, this Möbius strip embedded in \(Q = \mathbb{R} \times M\) is situated between two subsets of \(Q\) with \(u = \tilde{u} < 0\) and \(u = \tilde{u} > 0\), respectively. We therefore find a two-sided Möbius strip, which we denote by \(I = M_2\). Note, however, that its boundary \(\partial I\) is still diffeomorphic to a single circle, independently of the embedding. Further, it is well known that the Möbius strip is not inner-orientable, while the unconventional embedding renders \(M_2\) outer-orientable.

\item
Choosing \(u = -\tilde{u}, v = -\tilde{v}\), it follows analogously that \(I\) is diffeomorphic to a Möbius strip of width \(2a\). However, the former equation shows that in this case it has only one side, and so we denote it as \(I = M_1\). It follows that it is neither inner- nor outer-orientable, being embedded in \(Q = \mathbb{R}^2 \times S^1\).

\item
For \(u = -\tilde{u}, v = \tilde{v}\), we find from the second equation that \(I\) is diffeomorphic to the cylinder of height \(2a\), with its boundary \(\partial I\) constituted by two connected components given by \(v = \tilde{v} = \pm a\). Similarly to the first mentioned case, we have an unconventional embedding in \(Q = \mathbb{R} \times M\), as a consequence of which this cylinder has only one side, and will therefore be denoted by \(I = C_1\). This embedded manifold is inner-orientable, but not outer-orientable.

\item
Finally, if we choose \(u = \tilde{u}, v = \tilde{v}\), we find that \(I\) is the conventional embedding of the cylinder of height \(2a\) in the orientable space \(\mathbb{R}^2 \times S^1\), with two sides, and will therefore be denoted \(I = C_2\). It is both inner- and outer-orientable.
\end{enumerate}
We finally also specify the orientations we will be using. Here it is sufficient to specify them on the coordinate chart \((u, v, \phi)\), since these uniquely define the orientations on the second chart \((\tilde{u}, \tilde{v}, \tilde{\phi})\) by using the transition functions and continuity. Note that using the transition function on one connected component of the intersection of both charts would be sufficient, and orientability of the manifolds is equivalent to consistency between the two connected components.
\begin{figure}
\begin{center}
\subfigure[Inner orientation for the cylinder cases \(I \in \{C_1, C_2\}\). On \(I\), \((\partial_v, \partial_{\phi})\) is positively oriented.]{
\label{fig:morienti}
\tikzsetnextfilename{morienti}
\begin{tikzpicture}
\draw[white] (-7,2.5) rectangle (0,-2.5);
\fill[black!20!white] (-1,1.5) rectangle (-6,-1.5);
\draw[thick] (-1,1.5) -- (-6,1.5);
\draw[thick] (-1,-1.5) -- (-6,-1.5);

\draw[thick,dashed] (-2.5,1) -- (-3.5,0);
\draw[thick,->] (-3.5,0) -- (-4.5,-1) node [below left] {$u$};
\draw[thick,->] (-3.5,-2) -- (-3.5,2) node [right] {$v$};
\draw[thick,->] (-6.5,0) -- (-0.5,0) node [above] {$\phi$};

\draw[ultra thick,DarkGreen,->] (-2.5,0) arc (360:0:1);
\draw[ultra thick,DarkOrange,->] (-4.5,1.5) -- (-2.5,1.5);
\draw[ultra thick,DarkOrange,->] (-2.5,-1.5) -- (-4.5,-1.5);

\draw (-3.5,1.5) node [above right] {$a$};
\draw (-3.5,-1.5) node [below right] {$-a$};
\draw (-1,0.2) -- (-1,-0.2) node [below] {$\pi$};
\draw (-6,0.2) -- (-6,-0.2) node [below] {$-\pi$};
\end{tikzpicture}
}
\subfigure[Outer orientation for the two-sided cases \(I \in \{C_2, M_2\}\). On \(I\), \((\partial_u)\) is positively oriented.]{
\label{fig:moriento}
\tikzsetnextfilename{moriento}
\begin{tikzpicture}[decoration={markings,mark=at position 0.5 with {\arrow{>}}}]
\draw[white] (0,2.5) rectangle (7,-2.5);
\fill[black!20!white] (1,1.5) rectangle (6,-1.5);
\draw[thick] (1,1.5) -- (6,1.5);
\draw[thick] (1,-1.5) -- (6,-1.5);

\draw[thick,dashed] (4.5,1) -- (3.5,0);
\draw[thick,->] (3.5,0) -- (2.5,-1) node [below left] {$u$};
\draw[thick,->] (3.5,-2) -- (3.5,2) node [right] {$v$};
\draw[thick,->] (0.5,0) -- (6.5,0) node [above] {$\phi$};

\draw (3.5,1.5) node [above right] {$a$};
\draw (3.5,-1.5) node [below right] {$-a$};
\draw (6,0.2) -- (6,-0.2) node [below] {$\pi$};
\draw (1,0.2) -- (1,-0.2) node [below] {$-\pi$};

\draw[DarkGreen] (1.75,-0.5) node {$\boldsymbol{\odot}$};
\draw[DarkGreen] (1.75,0.5) node {$\boldsymbol{\odot}$};
\draw[DarkGreen] (2.75,-0.5) node {$\boldsymbol{\odot}$};
\draw[DarkGreen] (2.75,0.5) node {$\boldsymbol{\odot}$};
\draw[DarkGreen] (4.25,-0.5) node {$\boldsymbol{\odot}$};
\draw[DarkGreen] (4.25,0.5) node {$\boldsymbol{\odot}$};
\draw[DarkGreen] (5.25,-0.5) node {$\boldsymbol{\odot}$};
\draw[DarkGreen] (5.25,0.5) node {$\boldsymbol{\odot}$};
\draw[ultra thick,DarkOrange,postaction={decorate},dashed] (2.25,-2.25) arc [start angle=-90, end angle=90, x radius=0.375, y radius=0.75];
\draw[ultra thick,DarkOrange,postaction={decorate}] (2.25,-0.75) arc [start angle=90, end angle=270, x radius=0.375, y radius=0.75];
\draw[ultra thick,DarkOrange,postaction={decorate},dashed] (4.75,-2.25) arc [start angle=-90, end angle=90, x radius=0.375, y radius=0.75];
\draw[ultra thick,DarkOrange,postaction={decorate}] (4.75,-0.75) arc [start angle=90, end angle=270, x radius=0.375, y radius=0.75];
\draw[ultra thick,DarkOrange,postaction={decorate}] (2.25,0.75) arc [start angle=270, end angle=90, x radius=0.375, y radius=0.75];
\draw[ultra thick,DarkOrange,postaction={decorate},dashed] (2.25,2.25) arc [start angle=90, end angle=-90, x radius=0.375, y radius=0.75];
\draw[ultra thick,DarkOrange,postaction={decorate}] (4.75,0.75) arc [start angle=270, end angle=90, x radius=0.375, y radius=0.75];
\draw[ultra thick,DarkOrange,postaction={decorate},dashed] (4.75,2.25) arc [start angle=90, end angle=-90, x radius=0.375, y radius=0.75];
\end{tikzpicture}
}
\end{center}
\caption{Orientations on the embedded manifold \(I\) and its boundary \(\partial I\), shown in the first chart \((u, v, \phi)\). Appropriate transition functions must be used to obtain the picture in the second chart.}
\label{fig:morient}
\end{figure}
\begin{enumerate}
\item
We choose the inner orientation of the two inner-orientable manifolds, the cylinders \(C_{\bullet}\), such that \((\partial_v, \partial_{\phi})\) is positively ordered. It follows that at the boundary \(v = a\), where \(\partial_v\) is outward pointing, \(\partial_{\phi}\) will point in the positive direction, while at the boundary \(v = -a\), where the outward pointing direction is \(-\partial_v\), it will point in the negative direction. This is shown in figure~\ref{fig:morienti}.

Note that in both cases \(C_{\bullet}\) we have \(v = \tilde{v}\) on both connected components, and so the orientations take the same form on the second chart, by simply replacing \((\partial_v, \partial_{\phi})\) by \((\partial_{\tilde{v}}, \partial_{\tilde{\phi}})\).

\item
For the two outer-orientable, two-sided manifolds \(C_2\) and \(M_2\), we choose the outer orientation such that \(\partial_u\) points in the positive direction. In this case, it follows that the induced outer orientation on the boundary \(\partial I\) is such that the ordered pair consisting of \(\partial_u\) and the outward pointing tangent to \(I\), which is \(\partial_v\) at \(v = a\) and \(-\partial_v\) at \(v = -a\), is positively oriented. We display this choice in figure~\ref{fig:moriento}.

In this case we have \(u = \tilde{u}\) and thus \(\partial_u = \partial_{\tilde{u}}\) throughout both charts, and so the outer orientation of \(I\) takes the same form in both coordinates. For \(v\) and \(\tilde{v}\), we have to take into account that the sign may change across charts, but since this is accompanied by exchanging the boundaries \(\pm a\) and sign of the outward pointing vector, the outer orientation of \(\partial I\) is consistently defined.
\end{enumerate}

\subsection{Integrating one- and two-forms}\label{ssec:integ}
We now consider the integrals of twisted and untwisted differential forms on the manifolds \(I\) and their boundaries \(\partial I\) given in the previous section. For this purpose we first define the one-forms
\begin{subequations}
\begin{align}
\mathbf{U} &= U_a\dd x^a = U_u\dd u + U_v\dd v + U_{\phi}\dd\phi \in \Omega^1(Q)\,,\\
\boldsymbol{\mathfrak{T}} &= \mathfrak{T}_a\dd x^a \otimes \eth = \left(\mathfrak{T}_u\dd u + \mathfrak{T}_v\dd v + \mathfrak{T}_{\phi}\dd\phi\right) \otimes \eth \in \bar{\Omega}^1(Q)
\end{align}
\end{subequations}
in the first chart, where the components are functions of the coordinates \((u, v, \phi)\). It follows that in the second chart they read \(\mathbf{U} = \tilde{U}_a\dd\tilde{x}^a\) and \(\boldsymbol{\mathfrak{T}} = \tilde{\mathfrak{T}}_a\dd\tilde{x}^a \otimes \eth\), where
\begin{subequations}
\begin{align}
\tilde{U}_{\tilde{u}} &=
\begin{cases}
U_u & \text{if } 0 < \phi < \pi\,,\\
\epsilon_uU_u & \text{if } -\pi < \phi < 0\,,
\end{cases} &
\tilde{U}_{\tilde{v}} &=
\begin{cases}
U_v & \text{if } 0 < \phi < \pi\,,\\
\epsilon_vU_v & \text{if } -\pi < \phi < 0\,,
\end{cases} &
\tilde{U}_{\tilde{\phi}} &= U_{\phi}\,,\\
\tilde{\mathfrak{T}}_{\tilde{u}} &=
\begin{cases}
\mathfrak{T}_u & \text{if } 0 < \phi < \pi\,,\\
\epsilon_v\mathfrak{T}_u & \text{if } -\pi < \phi < 0\,,
\end{cases} &
\tilde{\mathfrak{T}}_{\tilde{v}} &=
\begin{cases}
\mathfrak{T}_v & \text{if } 0 < \phi < \pi\,,\\
\epsilon_u\mathfrak{T}_v & \text{if } -\pi < \phi < 0\,,
\end{cases} &
\tilde{\mathfrak{T}}_{\tilde{\phi}} &=
\begin{cases}
\mathfrak{T}_{\phi} & \text{if } 0 < \phi < \pi\,,\\
\epsilon_u\epsilon_v\mathfrak{T}_{\phi} & \text{if } -\pi < \phi < 0\,.
\end{cases}
\end{align}
\end{subequations}
Note the appearance of the additional factor \(\det\mathrm{diag}(\epsilon_u, \epsilon_v, 1) = \epsilon_u\epsilon_v\) for the twisted form case. We remark that smoothness of these forms on all of \(Q\) requires that the components \(\tilde{U}_a\) and \(\tilde{\mathfrak{T}}\) extend smoothly across \(\tilde{\phi} = \pi\). In particular, this implies continuity, which amounts to the conditions
\begin{subequations}\label{eq:cont}
\begin{align}
\lim_{\phi \to \pi}U_u(u, v, \phi) = \lim_{\tilde{\phi} \uparrow \pi}\tilde{U}_{\tilde{u}}(\tilde{u}, \tilde{v}, \tilde{\phi}) &= \tilde{U}_{\tilde{u}}(\tilde{u}, \tilde{v}, \pi) = \lim_{\tilde{\phi} \downarrow \pi}\tilde{U}_{\tilde{u}}(\tilde{u}, \tilde{v}, \tilde{\phi}) = \epsilon_u\lim_{\phi \to -\pi}U_u(u, v, \phi)\,,\\
\lim_{\phi \to \pi}U_v(u, v, \phi) = \lim_{\tilde{\phi} \uparrow \pi}\tilde{U}_{\tilde{v}}(\tilde{u}, \tilde{v}, \tilde{\phi}) &= \tilde{U}_{\tilde{v}}(\tilde{u}, \tilde{v}, \pi) = \lim_{\tilde{\phi} \downarrow \pi}\tilde{U}_{\tilde{v}}(\tilde{u}, \tilde{v}, \tilde{\phi}) = \epsilon_v\lim_{\phi \to -\pi}U_v(u, v, \phi)\,,\label{eq:contu}\\
\lim_{\phi \to \pi}U_{\phi}(u, v, \phi) = \lim_{\tilde{\phi} \uparrow \pi}\tilde{U}_{\tilde{\phi}}(\tilde{u}, \tilde{v}, \tilde{\phi}) &= \tilde{U}_{\tilde{\phi}}(\tilde{u}, \tilde{v}, \pi) = \lim_{\tilde{\phi} \downarrow \pi}\tilde{U}_{\tilde{\phi}}(\tilde{u}, \tilde{v}, \tilde{\phi}) = \lim_{\phi \to -\pi}U_{\phi}(u, v, \phi)\,,\\
\lim_{\phi \to \pi}\mathfrak{T}_u(u, v, \phi) = \lim_{\tilde{\phi} \uparrow \pi}\tilde{\mathfrak{T}}_{\tilde{u}}(\tilde{u}, \tilde{v}, \tilde{\phi}) &= \tilde{\mathfrak{T}}_{\tilde{u}}(\tilde{u}, \tilde{v}, \pi) = \lim_{\tilde{\phi} \downarrow \pi}\tilde{\mathfrak{T}}_{\tilde{u}}(\tilde{u}, \tilde{v}, \tilde{\phi}) = \epsilon_v\lim_{\phi \to -\pi}\mathfrak{T}_u(u, v, \phi)\,,\\
\lim_{\phi \to \pi}\mathfrak{T}_v(u, v, \phi) = \lim_{\tilde{\phi} \uparrow \pi}\tilde{\mathfrak{T}}_{\tilde{v}}(\tilde{u}, \tilde{v}, \tilde{\phi}) &= \tilde{\mathfrak{T}}_{\tilde{v}}(\tilde{u}, \tilde{v}, \pi) = \lim_{\tilde{\phi} \downarrow \pi}\tilde{\mathfrak{T}}_{\tilde{v}}(\tilde{u}, \tilde{v}, \tilde{\phi}) = \epsilon_u\lim_{\phi \to -\pi}\mathfrak{T}_v(u, v, \phi)\,,\label{eq:contt}\\
\lim_{\phi \to \pi}\mathfrak{T}_{\phi}(u, v, \phi) = \lim_{\tilde{\phi} \uparrow \pi}\tilde{\mathfrak{T}}_{\tilde{\phi}}(\tilde{u}, \tilde{v}, \tilde{\phi}) &= \tilde{\mathfrak{T}}_{\tilde{\phi}}(\tilde{u}, \tilde{v}, \pi) = \lim_{\tilde{\phi} \downarrow \pi}\tilde{\mathfrak{T}}_{\tilde{\phi}}(\tilde{u}, \tilde{v}, \tilde{\phi}) = \epsilon_u\epsilon_v\lim_{\phi \to -\pi}\mathfrak{T}_{\phi}(u, v, \phi)\,.
\end{align}
\end{subequations}
By a slight abuse notation (since strictly we have \(\phi \in (-\pi, \pi)\)), we may denote the limits on the left and right of these equations as \(U_a(u, v, \pm\pi)\) and \(\mathfrak{T}_a(u, v, \pm\pi)\), respectively. Further conditions must hold also for partial derivatives of the component functions, taking into account that also these may incur a sign in transitioning between charts; we will not write them here. It then follows that also the exterior derivatives of \(\mathbf{U}\) and \(\boldsymbol{\mathfrak{T}}\), given by
\begin{equation}
\dd\mathbf{U} = \partial_{[a}U_{b]}\dd x^a \wedge \dd x^b \in \Omega^2(Q)\,, \quad
\dd\boldsymbol{\mathfrak{T}} = \partial_{[a}\mathfrak{T}_{b]}\dd x^a \wedge \dd x^b \otimes \eth \in \bar{\Omega}^1(Q)\,,
\end{equation}
are smooth on all of \(Q\). Keeping these in mind, we can calculate the integrals over the embedded manifold \(I\) and its boundary \(\partial I\) for each case in which they are defined:
\begin{enumerate}
\item
We first consider the two inner-orientable manifolds, the cylinders \(I \in \{C_1, C_2\}\). In both cases we have \(\epsilon_v = 1\). In both cases the inner orientation allows us to integrate untwisted forms, and the integral of \(\mathbf{U}\) over the boundary \(\partial I\) is given by
\begin{equation}
\int_{\partial I}\mathbf{U} = \int_{-\pi}^{\pi}\dd\phi\,U_{\phi}(0, a, \phi) - \int_{-\pi}^{\pi}\dd\phi\,U_{\phi}(0, -a, \phi)\,,
\end{equation}
where the two terms represent the connected components \(v = \pm a\) of \(\partial I\). Further, integrating \(\dd\mathbf{U}\) over \(I\) yields
\begin{equation}
\begin{split}
\int_I\dd\mathbf{U} &= \int_{-a}^a\dd v\int_{-\pi}^{\pi}\dd\phi\left[\partial_vU_{\phi}(0, v, \phi) - \partial_{\phi}U_v(0, v, \phi)\right]\\
&= \int_{-\pi}^{\pi}\dd\phi\left[U_{\phi}(0, a, \phi) - U_{\phi}(0, -a, \phi)\right] - \int_{-a}^a\dd v\left[U_v(0, v, \pi) - U_v(0, v, -\pi)\right]\\
&= \int_{\partial I}\mathbf{U}\,,
\end{split}
\end{equation}
where the integral over \(\dd v\) vanishes due to the continuity condition~\eqref{eq:contu}, which reads \(U_v(0, v, \pi) = U_v(0, v, -\pi)\) for \(\epsilon_v = 1\).
\item
We then take a look at the two outer-orientable, two-sided manifolds \(I \in \{C_2, M_2\}\), which are characterized by \(\epsilon_u = 1\). In this case the outer orientation allows integrating twisted differential forms. Similarly to the previously discussed, untwisted case, we first consider the integral of the twisted one-form \(\boldsymbol{\mathfrak{T}}\) over the boundary \(\partial I\). Here we have to distinguish the different cases. For the cylinder \(I = C_2\), the boundary consists of two connected components at \(v = \tilde{v} = \pm a\). In contrast, the boundary of the Möbius strip \(I = M_2\) consists of only one connected components, since the sides \(v = \pm a\) are exchanged at the transition between \(\phi \to \pi\) and \(\phi \to -\pi\). In both cases, however, there exists a consistent outer orientation on the whole boundary, from which the integral can be calculated piecewise by twice using the first chart and reads
\begin{equation}
\int_{\partial I}\boldsymbol{\mathfrak{T}} = \int_{-\pi}^{\pi}\dd\phi\,\mathfrak{T}_{\phi}(0, a, \phi) - \int_{-\pi}^{\pi}\dd\phi\,\mathfrak{T}_{\phi}(0, -a, \phi)\,.
\end{equation}
Note that this component expression takes the same form as in the untwisted case; nevertheless, the geometry is very different. Similarly, integrating \(\dd\boldsymbol{\mathfrak{T}}\) over \(I\) yields
\begin{equation}
\begin{split}
\int_I\dd\boldsymbol{\mathfrak{T}} &= \int_{-a}^a\dd v\int_{-\pi}^{\pi}\dd\phi\left[\partial_v\mathfrak{T}_{\phi}(0, v, \phi) - \partial_{\phi}\mathfrak{T}_v(0, v, \phi)\right]\\
&= \int_{-\pi}^{\pi}\dd\phi\left[\mathfrak{T}_{\phi}(0, a, \phi) - \mathfrak{T}_{\phi}(0, -a, \phi)\right] - \int_{-a}^a\dd v\left[\mathfrak{T}_v(0, v, \pi) - \mathfrak{T}_v(0, v, -\pi)\right]\\
&= \int_{\partial I}\boldsymbol{\mathfrak{T}}\,,
\end{split}
\end{equation}
which again takes the same coordinate form as in the untwisted case. However, the important distinction is given by the fact that in this case the integral over \(\dd v\) vanishes due to the relation~\eqref{eq:contt}, which reads \(\mathfrak{T}_v(0, v, \pi) = \mathfrak{T}_v(0, v, -\pi)\) for \(\epsilon_u = 1\).
\end{enumerate}
This of course is expected from Stokes' theorem, and illustrates its applicability to the discussed manifolds.

\subsection{Flux through the embedded manifold $I$}\label{ssec:flux}
From the illustrative calculation in the preceding section, it is now straightforward to answer the question whether the flux through a Möbius strip is a well-defined quantity, and whether the integral form~\ref{eq:maxwell2} of Maxwell's equations can be applied. The answer can be summarized as follows:
\begin{enumerate}
\item
For the two-sided cylinder \(I = C_2\), both the magnetic flux and hence its time derivative \(\int_I\dot{\mathbf{B}}\), as well as the electric current and time derivative of electric displacement \(\int_I\left(\boldsymbol{\mathfrak{j}} + \dot{\boldsymbol{\mathfrak{D}}}\right)\) are well-defined quantities. Both equations~\eqref{eq:maxwell2} can be applied.
\item
For the one-sided cylinder \(I = C_1\), only the magnetic flux can be defined. The integral form of Faraday's law can thus be applied to this surface. However, the integral form of Ampere-Maxwell law cannot, since \(C_1\) is not outer-orientable, and so there is no well-defined notion of electric current or displacement through this surface.
\item
For the two-sided Möbius strip \(I = M_2\), one encounters the opposite situation: the Ampere-Maxwell law holds also in its integral form, but Faraday's law does not, since there is no well-defined notion of magnetic flux.
\item
On the one-sided Möbius strip \(I = M_1\), neither of the aforementioned quantities is well-defined.
\end{enumerate}
It should finally be noted that, of course, there is no failure of Maxwell's equations in their infinitesimal form on any of the given manifold. The only restriction arising from the non-orientability concerns the question whether the relevant quantities can be integrated over \(I\) or not.

\section{Conclusion}\label{sec:conclusion}
We have discussed the notion of flux through four different two-dimensional submanifolds, which are embedded in two different three-dimensional ambient spaces. These are both the standard embedding of a cylinder and a Möbius strip in an orientable embedding space and their non-standard embeddings in a non-orientable ambient space. Our derivation provides an illustrative example of the applicability of Stokes's theorem, and in turn the integral form of Maxwell's equations, to these manifolds. It shows that while for an orientable embedded space the intuitive conclusion that the flux through a cylinder is well-defined, while for a Möbius strip it does not, this conclusion is not valid if the embedded space itself is non-orientable, and one must distinguish between electric and magnetic quantities.

The illustration we presented in this paper invites for easy generalizations. An example which immediately suggests itself is the embedded submanifold defined by \(u^2 + v^2 = \tilde{u}^2 + \tilde{v}^2 = a^2\) in the coordinates we defined. It is obvious that \(I\) has vanishing boundary, \(\partial I = \emptyset\), and that it encloses the open set \(u^2 + v^2 = \tilde{u}^2 + \tilde{v}^2 < a^2\), and so it is two-sided and possesses an outer orientation defined by the outward pointing direction. One further finds that \(I\) is a torus for \(Q = \mathbb{R}^2 \times S^1\) and a Klein bottle for \(Q = \mathbb{R} \times M\). We leave it to the reader to check that the integral of a twisted two-form \(\boldsymbol{\mathfrak{T}}\) over \(I\) equals the integral of \(\dd\boldsymbol{\mathfrak{T}}\) over the enclosed interior, hence illustrating Gauss' law~\eqref{eq:maxwell3} for the charge inside a Klein bottle in a non-orientable embedding space. Another illustrative example is the volume \(|u| = |\tilde{u}| < b\), enclosed by the boundary \(|u| = |\tilde{u}| = b\), which we likewise leave to the interested reader.

\begin{acknowledgments}
The author gratefully acknowledges the full financial support by the Estonian Research Council through the Personal Research Funding project PRG2608 and the Center of Excellence TK202 ``Fundamental Universe''.
\end{acknowledgments}

\bibliography{references}

\begin{thebibliography}{21}%
\makeatletter
\providecommand \@ifxundefined [1]{%
 \@ifx{#1\undefined}
}%
\providecommand \@ifnum [1]{%
 \ifnum #1\expandafter \@firstoftwo
 \else \expandafter \@secondoftwo
 \fi
}%
\providecommand \@ifx [1]{%
 \ifx #1\expandafter \@firstoftwo
 \else \expandafter \@secondoftwo
 \fi
}%
\providecommand \natexlab [1]{#1}%
\providecommand \enquote  [1]{``#1''}%
\providecommand \bibnamefont  [1]{#1}%
\providecommand \bibfnamefont [1]{#1}%
\providecommand \citenamefont [1]{#1}%
\providecommand \href@noop [0]{\@secondoftwo}%
\providecommand \href [0]{\begingroup \@sanitize@url \@href}%
\providecommand \@href[1]{\@@startlink{#1}\@@href}%
\providecommand \@@href[1]{\endgroup#1\@@endlink}%
\providecommand \@sanitize@url [0]{\catcode `\\12\catcode `\$12\catcode
  `\&12\catcode `\#12\catcode `\^12\catcode `\_12\catcode `\%12\relax}%
\providecommand \@@startlink[1]{}%
\providecommand \@@endlink[0]{}%
\providecommand \url  [0]{\begingroup\@sanitize@url \@url }%
\providecommand \@url [1]{\endgroup\@href {#1}{\urlprefix }}%
\providecommand \urlprefix  [0]{URL }%
\providecommand \Eprint [0]{\href }%
\providecommand \doibase [0]{https://doi.org/}%
\providecommand \selectlanguage [0]{\@gobble}%
\providecommand \bibinfo  [0]{\@secondoftwo}%
\providecommand \bibfield  [0]{\@secondoftwo}%
\providecommand \translation [1]{[#1]}%
\providecommand \BibitemOpen [0]{}%
\providecommand \bibitemStop [0]{}%
\providecommand \bibitemNoStop [0]{.\EOS\space}%
\providecommand \EOS [0]{\spacefactor3000\relax}%
\providecommand \BibitemShut  [1]{\csname bibitem#1\endcsname}%
\let\auto@bib@innerbib\@empty
\bibitem [{\citenamefont {Pickover}(2006)}]{Pickover:2006ms}%
  \BibitemOpen
  \bibfield  {author} {\bibinfo {author} {\bibfnamefont {C.~A.}\ \bibnamefont
  {Pickover}},\ }\href@noop {} {\emph {\bibinfo {title} {The {M{\"o}bius}
  Strip}}}\ (\bibinfo  {publisher} {Thunder's Mouth Press},\ \bibinfo {address}
  {New York},\ \bibinfo {year} {2006})\BibitemShut {NoStop}%
\bibitem [{\citenamefont {Frankel}(2011)}]{Frankel:2011gop}%
  \BibitemOpen
  \bibfield  {author} {\bibinfo {author} {\bibfnamefont {T.}~\bibnamefont
  {Frankel}},\ }\href {https://doi.org/10.1017/cbo9780511817977} {\emph
  {\bibinfo {title} {The Geometry of Physics}}}\ (\bibinfo  {publisher}
  {Cambridge University Press},\ \bibinfo {year} {2011})\BibitemShut {NoStop}%
\bibitem [{\citenamefont
  {Fern{\'a}ndez-Jambrina}(2021)}]{Fernandez-Jambrina:2021fms}%
  \BibitemOpen
  \bibfield  {author} {\bibinfo {author} {\bibfnamefont {L.}~\bibnamefont
  {Fern{\'a}ndez-Jambrina}},\ }\bibfield  {title} {\bibinfo {title} {Flux
  through a m\"obius strip?},\ }\href
  {https://doi.org/10.1088/1361-6404/ac1e79} {\bibfield  {journal} {\bibinfo
  {journal} {European Journal of Physics}\ }\textbf {\bibinfo {volume} {42}},\
  \bibinfo {pages} {065804} (\bibinfo {year} {2021})},\ \Eprint
  {https://arxiv.org/abs/2108.06674} {2108.06674 [physics.ed-ph]} \BibitemShut
  {NoStop}%
\bibitem [{\citenamefont {Burke}(1985)}]{Burke:1985adg}%
  \BibitemOpen
  \bibfield  {author} {\bibinfo {author} {\bibfnamefont {W.~L.}\ \bibnamefont
  {Burke}},\ }\href {https://doi.org/10.1017/cbo9781139171786} {\emph {\bibinfo
  {title} {Applied differential geometry}}}\ (\bibinfo  {publisher} {Cambridge
  University Press},\ \bibinfo {year} {1985})\BibitemShut {NoStop}%
\bibitem [{\citenamefont {Hehl}\ and\ \citenamefont
  {Obukhov}(2001)}]{Hehl:2001ced}%
  \BibitemOpen
  \bibfield  {author} {\bibinfo {author} {\bibfnamefont {F.~W.}\ \bibnamefont
  {Hehl}}\ and\ \bibinfo {author} {\bibfnamefont {Y.}~\bibnamefont {Obukhov}},\
  }\href {https://doi.org/10.1007/978-1-4612-0051-2} {\emph {\bibinfo {title}
  {Foundations of Classical Electrodynamics}}}\ (\bibinfo  {publisher}
  {Birkhäuser},\ \bibinfo {address} {Boston},\ \bibinfo {year}
  {2001})\BibitemShut {NoStop}%
\bibitem [{\citenamefont {Gelman}(1970)}]{Gelman:1970hpv}%
  \BibitemOpen
  \bibfield  {author} {\bibinfo {author} {\bibfnamefont {H.}~\bibnamefont
  {Gelman}},\ }\bibfield  {title} {\bibinfo {title} {Handed products and axial
  vectors},\ }\href {https://doi.org/10.1119/1.1976412} {\bibfield  {journal}
  {\bibinfo  {journal} {Am. J. Phys.}\ }\textbf {\bibinfo {volume} {38}},\
  \bibinfo {pages} {599} (\bibinfo {year} {1970})}\BibitemShut {NoStop}%
\bibitem [{\citenamefont {Brevik}(1972)}]{Brevik:1972pav}%
  \BibitemOpen
  \bibfield  {author} {\bibinfo {author} {\bibfnamefont {I.}~\bibnamefont
  {Brevik}},\ }\bibfield  {title} {\bibinfo {title} {Polar and axial vectors in
  electrodynamics},\ }\href {https://doi.org/10.1119/1.1988028} {\bibfield
  {journal} {\bibinfo  {journal} {Am. J. Phys.}\ }\textbf {\bibinfo {volume}
  {40}},\ \bibinfo {pages} {550} (\bibinfo {year} {1972})}\BibitemShut
  {NoStop}%
\bibitem [{\citenamefont {Sorkin}(1977)}]{Sorkin:1977wq}%
  \BibitemOpen
  \bibfield  {author} {\bibinfo {author} {\bibfnamefont {R.}~\bibnamefont
  {Sorkin}},\ }\bibfield  {title} {\bibinfo {title} {{On the Relation Between
  Charge and Topology}},\ }\href {https://doi.org/10.1088/0305-4470/10/5/006}
  {\bibfield  {journal} {\bibinfo  {journal} {J. Phys. A}\ }\textbf {\bibinfo
  {volume} {10}},\ \bibinfo {pages} {717} (\bibinfo {year} {1977})}\BibitemShut
  {NoStop}%
\bibitem [{\citenamefont {Diemer}\ and\ \citenamefont
  {Hadley}(1999)}]{Diemer:1999hy}%
  \BibitemOpen
  \bibfield  {author} {\bibinfo {author} {\bibfnamefont {T.}~\bibnamefont
  {Diemer}}\ and\ \bibinfo {author} {\bibfnamefont {M.~J.}\ \bibnamefont
  {Hadley}},\ }\bibfield  {title} {\bibinfo {title} {{Charge and the topology
  of space-time}},\ }\href {https://doi.org/10.1088/0264-9381/16/11/308}
  {\bibfield  {journal} {\bibinfo  {journal} {Class. Quant. Grav.}\ }\textbf
  {\bibinfo {volume} {16}},\ \bibinfo {pages} {3567} (\bibinfo {year}
  {1999})},\ \Eprint {https://arxiv.org/abs/gr-qc/9905069}
  {arXiv:gr-qc/9905069} \BibitemShut {NoStop}%
\bibitem [{\citenamefont {Alvarez}(2008)}]{Alvarez:2004iy}%
  \BibitemOpen
  \bibfield  {author} {\bibinfo {author} {\bibfnamefont {M.}~\bibnamefont
  {Alvarez}},\ }\bibfield  {title} {\bibinfo {title} {{Torsion cycles as
  non-local magnetic sources in non-orientable spaces}},\ }\href
  {https://doi.org/10.1007/s00220-007-0378-0} {\bibfield  {journal} {\bibinfo
  {journal} {Commun. Math. Phys.}\ }\textbf {\bibinfo {volume} {277}},\
  \bibinfo {pages} {715} (\bibinfo {year} {2008})},\ \Eprint
  {https://arxiv.org/abs/hep-th/0405087} {arXiv:hep-th/0405087} \BibitemShut
  {NoStop}%
\bibitem [{\citenamefont {Pauschenwein}\ and\ \citenamefont
  {Svozil}(2004)}]{Pauschenwein:2004ems}%
  \BibitemOpen
  \bibfield  {author} {\bibinfo {author} {\bibfnamefont {G.}~\bibnamefont
  {Pauschenwein}}\ and\ \bibinfo {author} {\bibfnamefont {K.}~\bibnamefont
  {Svozil}},\ }\href@noop {} {\bibinfo {title} {{Electrodynamics on the
  M\"obius Strip}}} (\bibinfo {year} {2004}),\ \bibinfo {note} {diploma thesis,
  Technische Universit\"at Wien},\ \Eprint
  {https://arxiv.org/abs/physics/0411137} {arXiv:physics/0411137
  [physics.class-ph]} \BibitemShut {NoStop}%
\bibitem [{\citenamefont {Stewart}(2007)}]{Stewart:2007}%
  \BibitemOpen
  \bibfield  {author} {\bibinfo {author} {\bibfnamefont {S.~M.}\ \bibnamefont
  {Stewart}},\ }\bibfield  {title} {\bibinfo {title} {{Flexible Faraday cage
  with a twist: Surface charge on a M{\"o}bius strip}},\ }\href
  {https://doi.org/10.1119/1.2731268} {\bibfield  {journal} {\bibinfo
  {journal} {Phys. Teach.}\ }\textbf {\bibinfo {volume} {45}},\ \bibinfo
  {pages} {268} (\bibinfo {year} {2007})}\BibitemShut {NoStop}%
\bibitem [{\citenamefont {Itin}\ \emph {et~al.}(2010)\citenamefont {Itin},
  \citenamefont {Obukhov},\ and\ \citenamefont {Hehl}}]{Itin:2009ecs}%
  \BibitemOpen
  \bibfield  {author} {\bibinfo {author} {\bibfnamefont {Y.}~\bibnamefont
  {Itin}}, \bibinfo {author} {\bibfnamefont {Y.~N.}\ \bibnamefont {Obukhov}},\
  and\ \bibinfo {author} {\bibfnamefont {F.~W.}\ \bibnamefont {Hehl}},\
  }\bibfield  {title} {\bibinfo {title} {An electric charge has no screw sense
  -- a comment on the twistfree formulation of electrodynamics by da {Rocha} \&
  {Rodrigues}},\ }\href {https://doi.org/10.1002/andp.200910408} {\bibfield
  {journal} {\bibinfo  {journal} {Ann. Phys. (Berlin)}\ }\textbf {\bibinfo
  {volume} {19}},\ \bibinfo {pages} {35} (\bibinfo {year} {2010})},\ \Eprint
  {https://arxiv.org/abs/0911.5175} {arXiv:0911.5175 [physics.class-ph]}
  \BibitemShut {NoStop}%
\bibitem [{\citenamefont {Giulini}(2018)}]{Giulini:2009ts}%
  \BibitemOpen
  \bibfield  {author} {\bibinfo {author} {\bibfnamefont {D.}~\bibnamefont
  {Giulini}},\ }\bibfield  {title} {\bibinfo {title} {{Matter from Space}},\
  }\href {https://doi.org/10.1007/978-1-4939-7708-6_12} {\bibfield  {journal}
  {\bibinfo  {journal} {Einstein Stud.}\ }\textbf {\bibinfo {volume} {14}},\
  \bibinfo {pages} {363} (\bibinfo {year} {2018})},\ \Eprint
  {https://arxiv.org/abs/0910.2574} {arXiv:0910.2574 [physics.hist-ph]}
  \BibitemShut {NoStop}%
\bibitem [{\citenamefont {Dokuchaev}\ and\ \citenamefont
  {Eroshenko}(2014)}]{Dokuchaev:2013ssa}%
  \BibitemOpen
  \bibfield  {author} {\bibinfo {author} {\bibfnamefont {V.~I.}\ \bibnamefont
  {Dokuchaev}}\ and\ \bibinfo {author} {\bibfnamefont {Y.~N.}\ \bibnamefont
  {Eroshenko}},\ }\bibfield  {title} {\bibinfo {title} {{Nonorientable
  wormholes as portals to the mirror world}},\ }\href
  {https://doi.org/10.1103/PhysRevD.90.024056} {\bibfield  {journal} {\bibinfo
  {journal} {Phys. Rev. D}\ }\textbf {\bibinfo {volume} {90}},\ \bibinfo
  {pages} {024056} (\bibinfo {year} {2014})},\ \Eprint
  {https://arxiv.org/abs/1308.0896} {arXiv:1308.0896 [gr-qc]} \BibitemShut
  {NoStop}%
\bibitem [{\citenamefont {Hadley}(2002)}]{Hadley:2002fr}%
  \BibitemOpen
  \bibfield  {author} {\bibinfo {author} {\bibfnamefont {M.~J.}\ \bibnamefont
  {Hadley}},\ }\bibfield  {title} {\bibinfo {title} {{The Orientability of
  space-time}},\ }\href {https://doi.org/10.1088/0264-9381/19/17/308}
  {\bibfield  {journal} {\bibinfo  {journal} {Class. Quant. Grav.}\ }\textbf
  {\bibinfo {volume} {19}},\ \bibinfo {pages} {4565} (\bibinfo {year}
  {2002})},\ \Eprint {https://arxiv.org/abs/gr-qc/0202031}
  {arXiv:gr-qc/0202031} \BibitemShut {NoStop}%
\bibitem [{\citenamefont {Hadley}(2017)}]{Hadley:2017rkd}%
  \BibitemOpen
  \bibfield  {author} {\bibinfo {author} {\bibfnamefont {M.~J.}\ \bibnamefont
  {Hadley}},\ }\bibfield  {title} {\bibinfo {title} {{Electrodynamics and Time
  Orientability}},\ }\href {https://doi.org/10.1007/s10773-017-3344-4}
  {\bibfield  {journal} {\bibinfo  {journal} {Int. J. Theor. Phys.}\ }\textbf
  {\bibinfo {volume} {56}},\ \bibinfo {pages} {2007} (\bibinfo {year}
  {2017})},\ \Eprint {https://arxiv.org/abs/1703.05573} {arXiv:1703.05573
  [physics.gen-ph]} \BibitemShut {NoStop}%
\bibitem [{\citenamefont {Lemos}\ \emph {et~al.}(2022)\citenamefont {Lemos},
  \citenamefont {M{\"u}ller},\ and\ \citenamefont {Reboucas}}]{Lemos:2021jzy}%
  \BibitemOpen
  \bibfield  {author} {\bibinfo {author} {\bibfnamefont {N.~A.}\ \bibnamefont
  {Lemos}}, \bibinfo {author} {\bibfnamefont {D.}~\bibnamefont {M{\"u}ller}},\
  and\ \bibinfo {author} {\bibfnamefont {M.~J.}\ \bibnamefont {Reboucas}},\
  }\bibfield  {title} {\bibinfo {title} {{Probing spatial orientability of a
  Friedmann-Robertson-Walker spatially flat spacetime}},\ }\href
  {https://doi.org/10.1103/PhysRevD.106.023528} {\bibfield  {journal} {\bibinfo
   {journal} {Phys. Rev. D}\ }\textbf {\bibinfo {volume} {106}},\ \bibinfo
  {pages} {023528} (\bibinfo {year} {2022})},\ \Eprint
  {https://arxiv.org/abs/2110.07675} {arXiv:2110.07675 [gr-qc]} \BibitemShut
  {NoStop}%
\bibitem [{\citenamefont {Lemos}\ and\ \citenamefont
  {Reboucas}(2021)}]{Lemos:2021rya}%
  \BibitemOpen
  \bibfield  {author} {\bibinfo {author} {\bibfnamefont {N.~A.}\ \bibnamefont
  {Lemos}}\ and\ \bibinfo {author} {\bibfnamefont {M.~J.}\ \bibnamefont
  {Reboucas}},\ }\bibfield  {title} {\bibinfo {title} {{Orientability of space
  from electromagnetic quantum fluctuations}},\ }in\ \href
  {https://doi.org/10.1142/9789811269776_0056} {\emph {\bibinfo {booktitle}
  {{16th Marcel Grossmann Meeting on~Recent Developments in Theoretical and
  Experimental General Relativity, Astrophysics and Relativistic Field
  Theories}}}}\ (\bibinfo {year} {2021})\ \Eprint
  {https://arxiv.org/abs/2111.04161} {arXiv:2111.04161 [gr-qc]} \BibitemShut
  {NoStop}%
\bibitem [{\citenamefont {Lemos}\ \emph {et~al.}(2023)\citenamefont {Lemos},
  \citenamefont {M{\"u}ller},\ and\ \citenamefont {Reboucas}}]{Lemos:2022rms}%
  \BibitemOpen
  \bibfield  {author} {\bibinfo {author} {\bibfnamefont {N.~A.}\ \bibnamefont
  {Lemos}}, \bibinfo {author} {\bibfnamefont {D.}~\bibnamefont {M{\"u}ller}},\
  and\ \bibinfo {author} {\bibfnamefont {M.~J.}\ \bibnamefont {Reboucas}},\
  }\bibfield  {title} {\bibinfo {title} {{Probing time orientability of
  spacetime}},\ }\href {https://doi.org/10.1140/epjc/s10052-023-11642-4}
  {\bibfield  {journal} {\bibinfo  {journal} {Eur. Phys. J. C}\ }\textbf
  {\bibinfo {volume} {83}},\ \bibinfo {pages} {461} (\bibinfo {year} {2023})},\
  \Eprint {https://arxiv.org/abs/2211.00816} {arXiv:2211.00816 [gr-qc]}
  \BibitemShut {NoStop}%
\bibitem [{\citenamefont {Bieli{\'n}ska}\ and\ \citenamefont
  {Read}(2023)}]{Bielinska:2022rch}%
  \BibitemOpen
  \bibfield  {author} {\bibinfo {author} {\bibfnamefont {M.}~\bibnamefont
  {Bieli{\'n}ska}}\ and\ \bibinfo {author} {\bibfnamefont {J.}~\bibnamefont
  {Read}},\ }\bibfield  {title} {\bibinfo {title} {{Testing Spacetime
  Orientability}},\ }\href {https://doi.org/10.1007/s10701-022-00649-8}
  {\bibfield  {journal} {\bibinfo  {journal} {Found. Phys.}\ }\textbf {\bibinfo
  {volume} {53}},\ \bibinfo {pages} {8} (\bibinfo {year} {2023})}\BibitemShut
  {NoStop}%
\end{thebibliography}%

\end{document}